\documentclass[11pt]{iopjournal}
\usepackage[reset,a4paper,margin=25mm,headheight=16pt,headsep=8mm]{geometry}
\usepackage[T1]{fontenc}
\usepackage{lmodern,microtype,amsmath,amssymb,bm,graphicx,booktabs,array}
\usepackage[numbers,sort&compress]{natbib}
\hypersetup{colorlinks=true,linkcolor=blue!45!black,citecolor=blue!45!black,urlcolor=blue!45!black}
\hypersetup{pdftitle={Charge visibility and surface dephasing from paired two-level systems},pdfauthor={Z. Yue}}
\makeatletter
\long\def\@makecaption#1#2{\vskip\abovecaptionskip
  {\small\raggedright\textbf{#1.} #2\par}\vskip\belowcaptionskip}
\makeatother
\fancyhfoffset[L]{0pt}
\renewcommand{\footrulewidth}{0pt}
\renewcommand{\author}[1]{\par\vspace{4mm}\noindent{\large #1}\par\vspace{2mm}}
\renewcommand{\affil}[1]{\noindent{\small #1}\par}
\renewcommand{\email}[1]{\par\vspace{2mm}\noindent{\small E-mail: #1}\par}
\renewcommand{\keywords}[1]{\par\vspace{2mm}\noindent{\small Keywords: #1}\par}
\renewenvironment{abstract}{\par\vspace{5mm}\hrule\vspace{3mm}\noindent\textbf{Abstract}\par\smallskip\normalsize}{\par\vspace{3mm}\hrule\vspace{3mm}}
\let\tabular\oldtabular

\newcommand{\dd}{\mathrm d}

\newcommand{\qint}{\int\!\frac{\dd^2q}{(2\pi)^2}}

\begin{document}
\title{Charge visibility and surface dephasing\\from paired two-level systems}
\author{Z. Yue}
\affil{Fundamental Sciences, Hainan Bielefeld University of Applied Sciences (BiUH), Danzhou, Hainan, China}
\email{\href{mailto:zyphysics98@gmail.com}{zyphysics98@gmail.com}}
\begin{abstract}
Can two localized two-level systems form a soft collective excitation
while becoming less visible to surface electrons? We compare an interacting
four-state dimer with two uncoupled defects at the same positions in a film
with two conducting surfaces. Electrons on both surfaces screen the defects
and drive their relaxation. We calculate equilibrium field fluctuations
from the total retarded interaction, retaining correlations between the
direct and induced fields. To first order in defect density, virtual
polarization changes the low-temperature electronic Nyquist dephasing
rate. At long wavelengths, the sign of the pairing-induced change depends
on how pairing alters the polarizability of the charge mode that couples
to the surfaces. In our baseline model, both dipoles are perpendicular
to the film. Pairing enhances the differential response but reduces the
common-charge polarizability by about 90\%. At the chosen density, the
paired rate exceeds the unpaired rate by about 7.5 parts per million of
the defect-free rate. The temperature dependence remains nearly linear.
Along a specified uniaxial strain path at 2~mK, the difference between
the paired and unpaired rates changes sign even as the total paired rate
increases. Including mean-charge
redistribution at fixed chemical potential shifts the crossing for the top
surface. Strain-resolved spectroscopy of the common and differential
charge responses offers a direct test of this mechanism.
\end{abstract}

\section{Introduction}
Localized two-level systems (TLSs) can influence electronic coherence through
their electric dipoles. Their contribution depends on occupations and matrix elements as well
as on the density of low-energy states \cite{Ahn2001,Aleiner2001}. Interacting
TLSs can form soft collective excitations \cite{BurinKagan1995,Gutman2016}, and
interacting-defect noise is relevant to quantum devices
\cite{Faoro2015,Mickelsen2023}. A softer excitation, however, need not couple
more strongly to the charge mode measured by an extended conducting surface.

The distinction matters when the same electrons both probe and relax the
defects. The screened defect field is then correlated with the direct
electronic field. Adding a positive TLS noise spectrum to an unchanged
Nyquist background omits the induced-field interference. We therefore hold the number of defects and the electronic environment
fixed and calculate the equilibrium field fluctuations from the total
retarded interaction.

\begin{figure}[!tbp]
\centering\includegraphics[width=\linewidth]{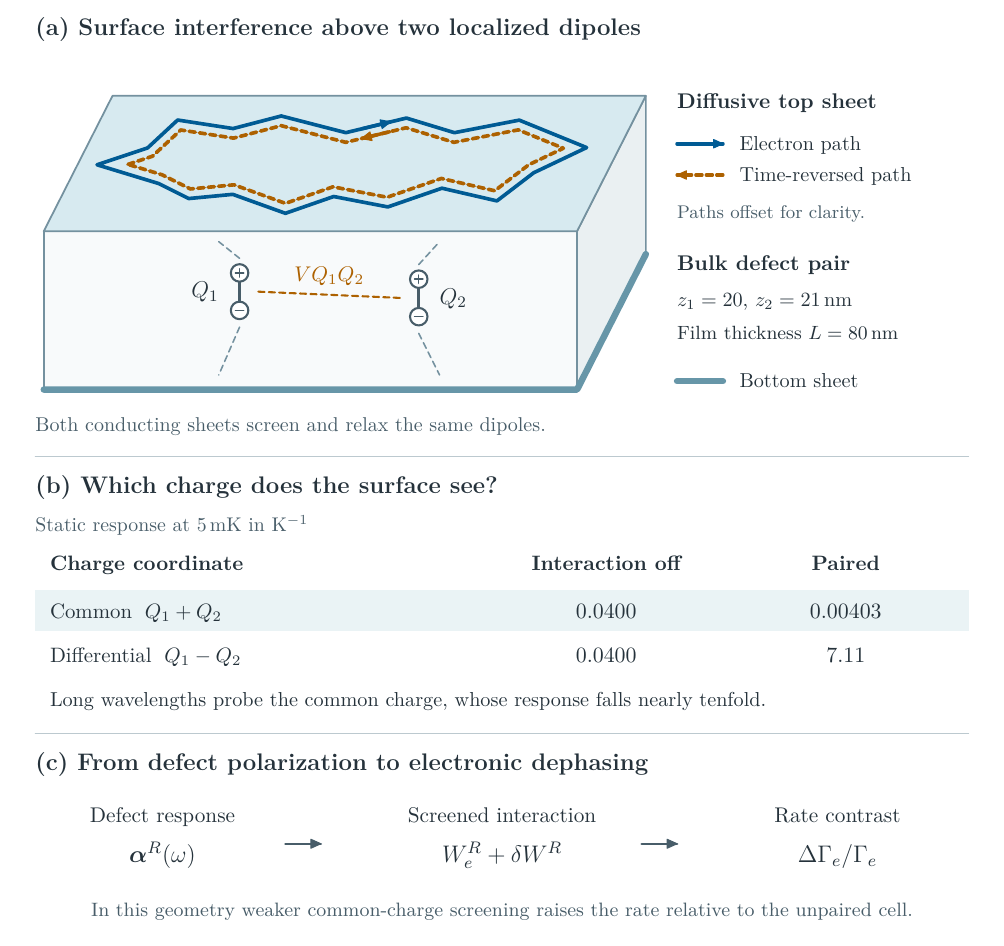}
\caption{Charge visibility in a film with two conducting surfaces.
(a) The blue solid and gold dashed paths trace the same closed electron
trajectory in opposite directions. They are offset for clarity. The lobes
illustrate one orientation of each normal dipole. Grey dashed links denote
coupling to the sheets. (b) Coherent polarizabilities of the common and
differential defect charges at $5$~mK, using the same parent defects with and
without their mutual interaction. A long-wavelength probe sees the common
charge. Its dipole field has opposite signs on the two sheets.
(c) The cluster polarizability modifies the screened interaction. The total
interaction determines the rate contrast between the two cells.}
\label{fig:physical}
\end{figure}

Figure~\ref{fig:physical} illustrates the model. We work to first order in the
density of cells, each containing two parent TLSs. We calculate the local
susceptibility using all four states and obtain the interaction and probe
vertices from the same screened Green function. In the low-temperature virtual-transition
limit, the correction reduces to a matrix derivative of the two-sheet
Nyquist kernel. This gives a simple sign criterion: the relevant quantity is
the susceptibility of the charge combination coupled to the electronic
mode, not the smallest cluster gap or the largest susceptibility eigenvalue.
In our baseline example, pairing enhances the differential susceptibility
but reduces the common-charge polarizability to about one tenth of its
unpaired value. The resulting weaker screening slightly increases the
Nyquist rate relative to the unpaired reference.

In the baseline geometry the predicted contrast is a few parts per
million, superimposed on an electronic rate that remains approximately
linear in temperature. The fractional temperature dependence reported in
surface-dominant topological-insulator films \cite{Liao2017} motivates the
setting. The calculation does not reproduce a $T^{3/5}$ dephasing law. The scalar electrostatic reasoning also
applies to ordinary diffusive two-dimensional conductors. The Dirac surface spectrum enters through the density of states (DOS)
and the kinetic model.

A related preprint \cite{YuePreprint2026} separates the contributions of
different noise sources to surface dephasing and examines how film and gate
capacitances control the dielectric contribution. Here we use the same
screening framework to ask how pairing changes the electronic dephasing
rate. We derive a charge-selection criterion for the sign of this change
and calculate its effect in a finite device. At fixed geometry, we find
extended regions of both signs. We then vary strain to test whether the
sign change persists as the defect energies, charge mixing, electrostatics
and electronic background vary together. The calculation assumes dilute
defects and weak coupling to the electronic bath.

\section{Fixed parent cells and their full charge response}
\label{sec:cluster}
We set $\hbar=k_B=1$, with energies in kelvin and lengths in nanometres.
The dimensionless coordinate of parent defect $i$ is
\begin{equation}
 Q_i=a_i\sigma_i^z+b_i\sigma_i^x,\quad a_i^2+b_i^2=1,\qquad
 H_\lambda=\sum_{i=1}^2\frac{E_i}{2}\sigma_i^z+\lambda VQ_1Q_2.
 \label{eq:fullH}
\end{equation}
The physical dipole is $ed_i\bm n_iQ_i$. All four eigenstates of
$H_\lambda$ are retained. The interaction-on case has $\lambda=1$;
$\lambda=0$ removes the \emph{whole} static interaction, not only its exchange
part. Positions, charge operators, electronic bath, parent density, $D$ and
carrier density are identical in the comparison. Formally the reference is
obtained with an instantaneous compensating interaction $-VQ_1Q_2$; an
experimental implementation of that compensation is not assumed.

The virtual-screening contrast uses connected charge fluctuations and holds
mean carrier densities and elastic disorder fixed. Section~\ref{sec:strain}
separately evaluates uniform mean-charge DOS feedback at fixed contact
potential; the associated elastic-scattering changes remain outside the model.
In the example below the change in the two mean coordinates is approximately
$(1.87,0.076)$, which is not small. A physical comparison would need to
compensate the mean electrostatic potential, match carrier density and diffusion
constant, and account for static-disorder changes separately. Thus this is a
controlled Hamiltonian comparison, not a proposal to turn off a real dipolar
interaction while leaving every device property unchanged.

Let $\epsilon_m,p_m$ denote the eigenenergies and Gibbs probabilities, and
$\omega_{nm}=\epsilon_n-\epsilon_m>0$. We use a polarizability convention with
positive static response and positive absorption at positive frequency:
\begin{equation}
 \boldsymbol\alpha_{\rm coh}^R(\omega)=
 \sum_{m<n}\boldsymbol R_{mn}
 \left[\frac{1}{\omega_{nm}-\omega-i0}
       +\frac{1}{\omega_{nm}+\omega+i0}\right].
 \label{eq:alpha}
\end{equation}
Here $(R_{mn})_{ij}=(p_m-p_n)(Q_i)_{mn}(Q_j)_{nm}$. For the real
Hamiltonian used here every residue is a positive semidefinite real matrix. This $\boldsymbol\alpha$ is the response to a perturbation
$-\sum_i f_iQ_i$; it is the negative of the retarded Green-function convention
$-i\theta(t)\langle[Q_i(t),Q_j(0)]\rangle$.

A soft line in an excited sector remains thermally inaccessible at low
$T$. Even a ground-doublet line has the Fermi-level Pauli-weighted source mass
\begin{equation}
 B_{mn}(\bm q,T)=\frac{2(p_m-p_n)}{\sinh(\omega_{nm}/T)}
 \left|\sum_i\gamma_i(\bm q,\omega_{nm})(Q_i)_{mn}\right|^2.
 \label{eq:lineweight}
\end{equation}
It vanishes for fixed gap as $T\to0$. Virtual polarization, in contrast,
can remain finite in that limit and modify the \emph{electronic} interaction.
It does not create a finite zero-temperature dephasing rate.

There are $n_c=n_0/2$ cells per unit area, where $n_0$ counts original TLSs.
If a prescribed fraction $f$ of cells has the interaction on, the first-density
response interpolates linearly between the two references. A dimer replaces
its two parents; its new soft line is never added to an unchanged copy of
those parents. The fraction is an input, not an equilibrium pairing
probability. Intercell connected clusters enter at higher density order.

\filbreak
\section{One electrostatic geometry and one electronic bath}
\label{sec:environment}
The film occupies $0<z<L$, with the top sheet at $z=0$. Define
$C=e^2/(4\pi\epsilon_0\epsilon)$, and let the two conducting sheets have the
same thermodynamic density of states $\nu$. Their bare interaction matrix is
\begin{equation}
 \boldsymbol v(q)=\frac{2\pi C}{q}
 \begin{pmatrix}1&e^{-qL}\\e^{-qL}&1\end{pmatrix}.
 \label{eq:bareV}
\end{equation}
For normal dipoles the unscreened sheet-to-defect vertex is
\begin{equation}
 \boldsymbol h_i(\bm q)=2\pi Cd_i e^{-i\bm q\cdot\bm\rho_i}
 \begin{pmatrix}e^{-qz_i}\\-e^{-q(L-z_i)}\end{pmatrix}.
 \label{eq:bareh}
\end{equation}
The screened vertices and electronic interaction are
\begin{equation}
 \boldsymbol\gamma^R=(\boldsymbol I+\boldsymbol v\boldsymbol\Pi^R)^{-1}
 \boldsymbol h,\qquad
 \boldsymbol W_e^R=(\boldsymbol v^{-1}+\boldsymbol\Pi^R)^{-1}.
 \label{eq:screened}
\end{equation}
The static real-space Green function associated with the same sheets supplies
$V$ by two dipole derivatives. It includes both direct and image terms.

For the bath integrals we use a conserving angular-kinetic continuation
\cite{Gornyi2004},
\begin{equation}
 P_{00}=\langle0|(\mathcal C+i v_Fq\cos\theta-i\omega)^{-1}|0\rangle,
 \qquad \Pi^R=\nu(1+i\omega P_{00}).
 \label{eq:kinetic}
\end{equation}
For one ideal Dirac cone with short-range scalar disorder,
$c_0=0$, $c_{\pm1}=\nu_{\rm tr}$, $c_{|m|\ge2}=2\nu_{\rm tr}$,
$D=v_F^2/(2\nu_{\rm tr})$, and $\nu=k_F/(2\pi v_F)$.
This continuation covers $q\ell$ of order one while retaining
$q\ll k_F$ and $k_F\ell\gg1$. It is not a finite-$q/k_F$ quantum calculation
\cite{Wunsch2006}. The new low-temperature Nyquist contrast is supported at
much smaller $q$ than the isolated high-frequency defect response.

\subsection{A shared-bath population generator}
The positive-frequency electron-hole covariance of the local fields is
\begin{align}
 \boldsymbol A(\omega)&=\sum_{s=t,b}\nu\qint
  \boldsymbol\gamma_s^{R\dagger}\boldsymbol\gamma_s^R
  2\operatorname{Re}P_{00}(q,\omega),\\
 \boldsymbol G_\downarrow(\omega)&=
 \frac{\omega\boldsymbol A(\omega)}{1-e^{-\omega/T}},\qquad
 \boldsymbol G_\uparrow=e^{-\omega/T}\boldsymbol G_\downarrow.
 \label{eq:bathcov}
\end{align}
Transitions at the same Bohr frequency are grouped in the same global
Davies jump. Off-diagonal correlations between the two sites are retained.
For this Hamiltonian the diagonal population sector closes under the generator.
Its column generator $\mathsf R$ obeys $\mathsf R\bm p=0$ and detailed balance.
If $\lambda_a>0$ are its relaxation rates and $\bm u_a$ its charge-amplitude
vectors, the low-frequency population susceptibility is
\begin{equation}
 \boldsymbol\alpha_{\rm pop}^R(\omega)=
 \frac1T\sum_a\bm u_a\bm u_a^T\frac{\lambda_a}{\lambda_a-i\omega},
 \qquad \sum_a\bm u_a\bm u_a^T=\operatorname{Cov}(\bm Q_{\rm diag}).
 \label{eq:pop}
\end{equation}
This formula is used only within a declared low-frequency band. Extending a
Markov line shape arbitrarily far from its pole can violate microscopic
quantum spectral relations \cite{You2021}. The coherent residues in
Eq.~\eqref{eq:alpha} are not replaced by such global Lorentzian tails.

\subsection{Total-field consistency}
At first order in cell density, the retarded interaction correction is
\begin{equation}
 \delta W_{tt}^R(\bm q,\omega)=
 -n_c\sum_{ij}\gamma_{ti}^R(\bm q,\omega)
 \alpha_{ij}^R(\omega)\gamma_{tj}^R(-\bm q,\omega).
 \label{eq:Tmatrix}
\end{equation}
The second vertex reverses spatial momentum; it is \emph{not} complex
conjugated at the same frequency. The total equilibrium noise follows from
$-\operatorname{Im}(W_e^R+\delta W^R)$ and fluctuation--dissipation.
The Pauli-modified Fermi-level factor is $2/\sinh(\omega/T)$
\cite{Marquardt2007,vonDelft2007}. Equation~\eqref{eq:Tmatrix} includes the
interference of the induced and direct fields. Its correction can have either
sign. A separate positive source spectrum is useful as a diagnostic but is
not a replacement for this total-field expression.

Local static bath shifts are absorbed into the specified $E_i$ and $V$.
The same TLS polarizability is not inserted again into the host $\Pi^R$.
We retain leading weak cluster--electron coupling and leading cell density,
with Coulomb screening in the host resummed in the random-phase
approximation (RPA). The interaction-on/off
comparison does not constitute an all-orders electronic Cooperon calculation.

\section{A low-temperature sign criterion}
\label{sec:sign}
Let $\Omega_\ast$ be the smallest positive transition frequency with a nonzero
coherent charge residue in the cell. When $T\ll\Omega_\ast$, the leading virtual
response is $\boldsymbol\alpha_0=\boldsymbol\alpha_{\rm coh}(0)$.
To first order in the cell density, Eq.~\eqref{eq:Tmatrix} is equivalent to
\begin{equation}
 \delta\boldsymbol v(\bm q)=-\frac{n_0}{2}
 \boldsymbol h(\bm q)\boldsymbol\alpha_0\boldsymbol h(-\bm q)^T.
 \label{eq:dv}
\end{equation}
The thermodynamic population susceptibility must not be substituted for
$\boldsymbol\alpha_0$ when the electronic frequencies exceed the population
rates. Its dynamics and thermally activated variance are treated separately.

For two equal diffusive sheets write $g=2\pi\nu D$, $\boldsymbol F=\nu\boldsymbol v$,
and
\begin{equation}
 r(F)=\frac{F^2}{(1+F)(2+F)},\qquad
 c(q)=\bm e_t^T r(\boldsymbol F(q))\bm e_t,\quad \bm e_t=(1,0)^T.
 \label{eq:r}
\end{equation}
This charge-mode factor is consistent with the equilibrium interaction
correction framework \cite{Altshuler1982,Altshuler1998,LiaoTheory2017}.
The specified self-consistent leading-log equation is
\begin{equation}
 \Gamma_e=\frac{2T}{g}\int_{q_0}^{q_T}\!\frac{\dd q}{q}c(q),\quad
 q_0=\sqrt{\Gamma_e/D},\quad q_T=\sqrt{T/D}.
 \label{eq:nyquist}
\end{equation}
Order-one cutoff constants and subleading transport corrections are not fixed
by this equation. In particular, the numerical examples at $g\simeq11$ are
not predictions with parts-per-million material accuracy.

The matrix derivative, not just separate eigenvalue shifts, gives
\begin{align}
 \delta c&=\bm e_t^T\mathcal L_r(\boldsymbol F)[\nu\delta\boldsymbol v]\bm e_t,
 \qquad \boldsymbol A_j=(\boldsymbol F+j\boldsymbol I)^{-1},\nonumber\\
 \mathcal L_r(\boldsymbol F)[\boldsymbol E]
 &=-\boldsymbol A_1\boldsymbol E\boldsymbol A_1
  +4\boldsymbol A_2\boldsymbol E\boldsymbol A_2.
 \label{eq:frechet}
\end{align}
Off-diagonal mixing between the sheet charge modes is retained. Differentiating
the infrared boundary in Eq.~\eqref{eq:nyquist} gives
\begin{equation}
 \delta\Gamma_e=
 \frac{(2T/g)\int_{q_0}^{q_T}(\dd q/q)\delta c(q)}
      {1+Tc(q_0)/(g\Gamma_e)}.
 \label{eq:dGamma}
\end{equation}
Dropping this denominator changes the response at the same density order.

In the long-wavelength limit $qL,qz_i,q\rho\ll1$,
$\boldsymbol h\simeq h_0(1,-1)^T(1,1)$, for equal normal dipole lengths $d$, with $h_0=2\pi Cd$.
Only the common-charge cluster susceptibility
\begin{equation}
 s=\bm 1^T\boldsymbol\alpha_0\bm1
 \label{eq:bright}
\end{equation}
then couples to the antisymmetric sheet mode. Its host eigenvalue tends to
$F_-=\kappa L$, where $\kappa=2\pi C\nu$, while $F_+$ diverges.
Consequently,
\begin{equation}
 \frac{\partial c}{\partial n_0}
 =-\frac{\nu h_0^2}{2}r'(\kappa L)s.
 \label{eq:signcriterion}
\end{equation}
Since $r'(x)>0$ for $x>0$, a paired cell with
$s_{\rm p}<s_{\rm u}$ screens less effectively and has a \emph{larger}
electronic Nyquist rate than the unpaired reference. Both kinds of defects
can still reduce that rate relative to the defect-free host. The sign compares
observable charge combinations; a large eigenvalue of $\boldsymbol\alpha_0$
in a nearly dark direction does not determine it.

At asymptotically small $q$, $c_0=[1+r(\kappa L)]/2$ is constant. With
$x=\Gamma_e/T$ and $x=(c_0/g)\ln(1/x)$,
\begin{equation}
 \frac{\Delta\Gamma_e}{\Gamma_e}=
 \frac{\Delta c}{c_0}\frac{\ln(1/x)}{1+\ln(1/x)},
 \qquad \Delta\equiv\text{paired}-\text{unpaired}.
 \label{eq:asymptotic}
\end{equation}
Thus the leading low-temperature pairing contrast changes an approximately
linear-in-$T$ electronic rate coefficient. It does not generate a new
fractional temperature exponent.

\section{Specified geometry, finite contacts and quantitative checks}
\label{sec:example}
\begin{figure}[!tbp]
\centering\includegraphics[width=\linewidth]{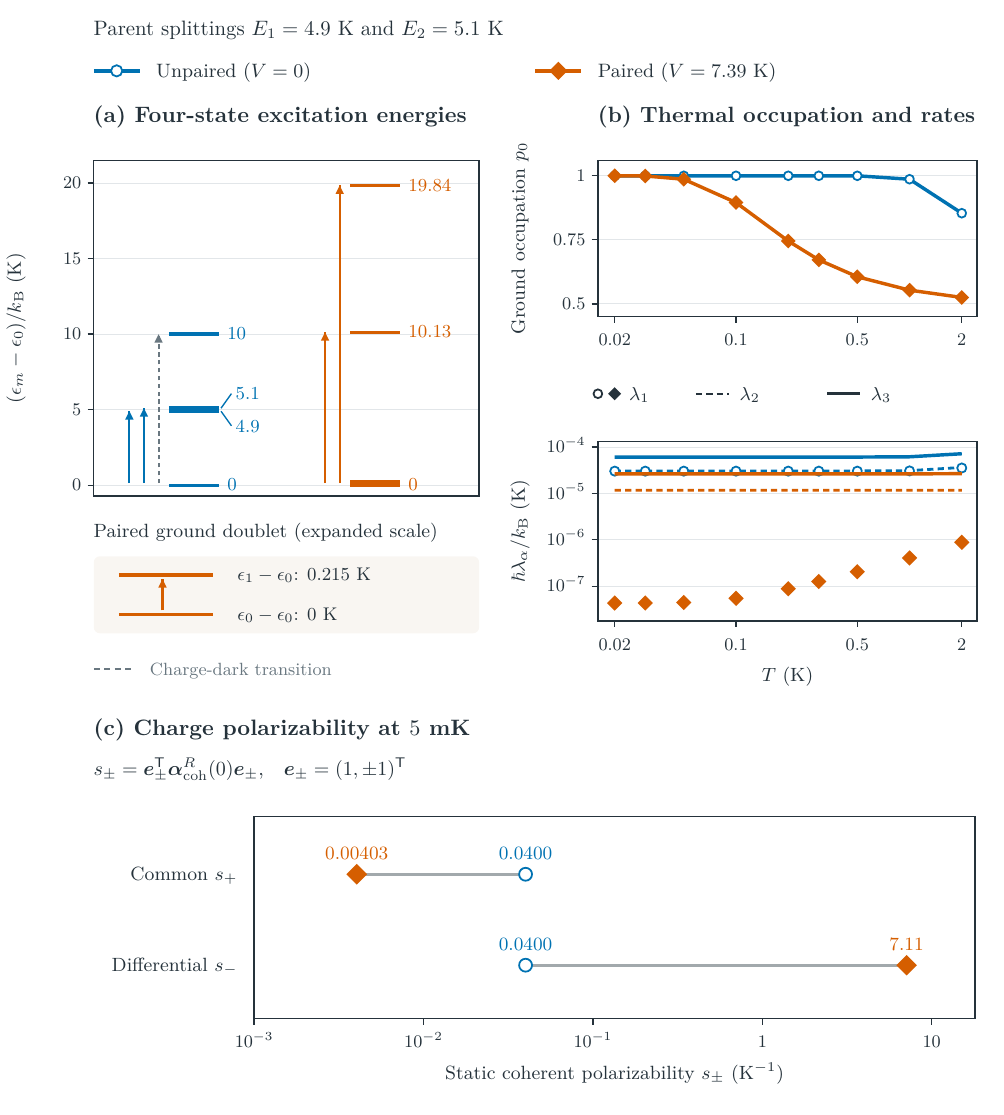}
\caption{Complete four-state interaction-on/off comparison.
(a) Four-state excitation spectra, including a resolved view of the paired
ground gap; (b) ground-state probabilities and all population relaxation
rates; (c) the common and differential static coherent charge susceptibilities at
$5$ mK. Positions, charge coordinates and electronic bath are held fixed.
The static response of the
common charge $Q_1+Q_2$ is small in the paired cell despite a large response of
the differential coordinate. Population rates are generated by the same
screened electronic covariance. The interaction-off case is a theoretical
counterfactual, not an asserted experimental switch.}
\label{fig:common}
\end{figure}

Table~\ref{tab:parameters} fixes the example before comparing the spectra.
The two dipoles are normal to the film and laterally separated by $3$ nm.
The screened interaction $V=7.39$ K is too large for the weak-coupling
rotating-wave approximation. We therefore diagonalize
Eq.~\eqref{eq:fullH} exactly. The parent detuning is selected
to resolve bath-broadened Bohr frequencies, not to tune a target exponent.
The paired ground gap is $0.215$ K. At $5$ mK,
$s_{\rm u}=0.0400$ K$^{-1}$ and $s_{\rm p}=0.00403$ K$^{-1}$, although the
largest paired susceptibility eigenvalue is $3.55$ K$^{-1}$.
Figure~\ref{fig:common} displays this distinction and the shared-bath kinetics.

\begin{table}[tb]
\centering\small
\caption{Baseline film and defect parameters for the interaction-on and
interaction-off comparison. The two surfaces have identical electronic
parameters. The assumed parent density converts the dilute response
coefficient into a rate shift.}
\label{tab:parameters}
\medskip
\renewcommand{\arraystretch}{1.17}
\begin{tabular*}{0.97\linewidth}{@{}l@{\extracolsep{\fill}}ll@{}}
\toprule
Quantity & Symbol & Model value\\
\midrule
Film thickness and defect depths & $L,\;(z_1,z_2)$ & $80,\;(20,21)$~nm\\
Dipole length and lateral separation & $d,\;\rho$ & $1,\;3$~nm\\
Square device width & $W$ & $100\,\mu\mathrm m$\\
\addlinespace[3pt]
Parent splittings & $E_1,\;E_2$ & $4.9,\;5.1$~K\\
Charge mixing & $b_i^2$ & $0.05$ \;($a_i>0$)\\
Parent areal density & $n_0$ & $10^{-4}$~nm$^{-2}$\\
\addlinespace[3pt]
Coulomb coefficient & $C$ & $334.2$~K\,nm\\
Fermi velocity & $v_F$ & $3055$~K\,nm\\
Diffusion constant & $D$ & $32\,845$~K\,nm$^2$\\
Fermi and screening wave numbers & $k_F,\;\kappa$ & $1,\;0.109$~nm$^{-1}$\\
Mean free path & $\ell$ & $21.5$~nm\\
Sheet conductance (dimensionless) & $g$ & $10.8$\\
\bottomrule
\end{tabular*}
\end{table}

\subsection{Finite-device response}
For a square device with absorbing contacts along two opposite edges and
reflecting sidewalls, the Dirichlet--Neumann (DN) diffusion eigenvalues are
$\lambda_{nm}=\pi^2D(n^2+m^2)/W^2$, $n\ge1,m\ge0$.
Define the dimensionless zero-field trace reduction
\begin{equation}
 X(\Gamma)=\frac{4\pi D}{W^2}\sum_{n,m}
 \left[\frac1{\lambda_{nm}}-\frac1{\lambda_{nm}+\Gamma}\right].
 \label{eq:X}
\end{equation}
Its first-order contrast is
\begin{equation}
 \Delta X=S(W,\Gamma_e)\frac{\Delta\Gamma_e}{\Gamma_e},\qquad
 S=\frac{4\pi D}{W^2}\sum_{n,m}
       \frac{\Gamma_e}{(\lambda_{nm}+\Gamma_e)^2}.
 \label{eq:DX}
\end{equation}
The difference is ultraviolet convergent and $S\to1$ for large $W$.
The trace describes the return probability. Relating it to a measured
conductance requires the spatial current weights for the contacts
\cite{Texier2004}. We do not fit a finite-field Hikami--Larkin--Nagaoka
curve. Reflecting confinement alone is not an
escape mechanism.

The host bath is approximated by the bulk two-sheet bath when
$W\gg L_{\phi,e}=\sqrt{D/\Gamma_e}$. At $2$--$5$ mK,
$W/L_{\phi,e}=9.6$--$15.2$ and the escape-to-background rate ratio is
$0.11$--$0.043$. The exact DN trace includes propagation escape, while the
remaining finite-device modification of the electronic bath is not calculated.
The width scan in Section~3 of the Supplementary Material therefore
isolates the boundary response at fixed host parameters. Cooling a device
of fixed width eventually invalidates
$W\gg L_{\phi,e}$, so the bulk linear law is not extrapolated to arbitrarily
low temperature at fixed $W$.

\begin{figure}[!tbp]
\centering\includegraphics[width=\linewidth]{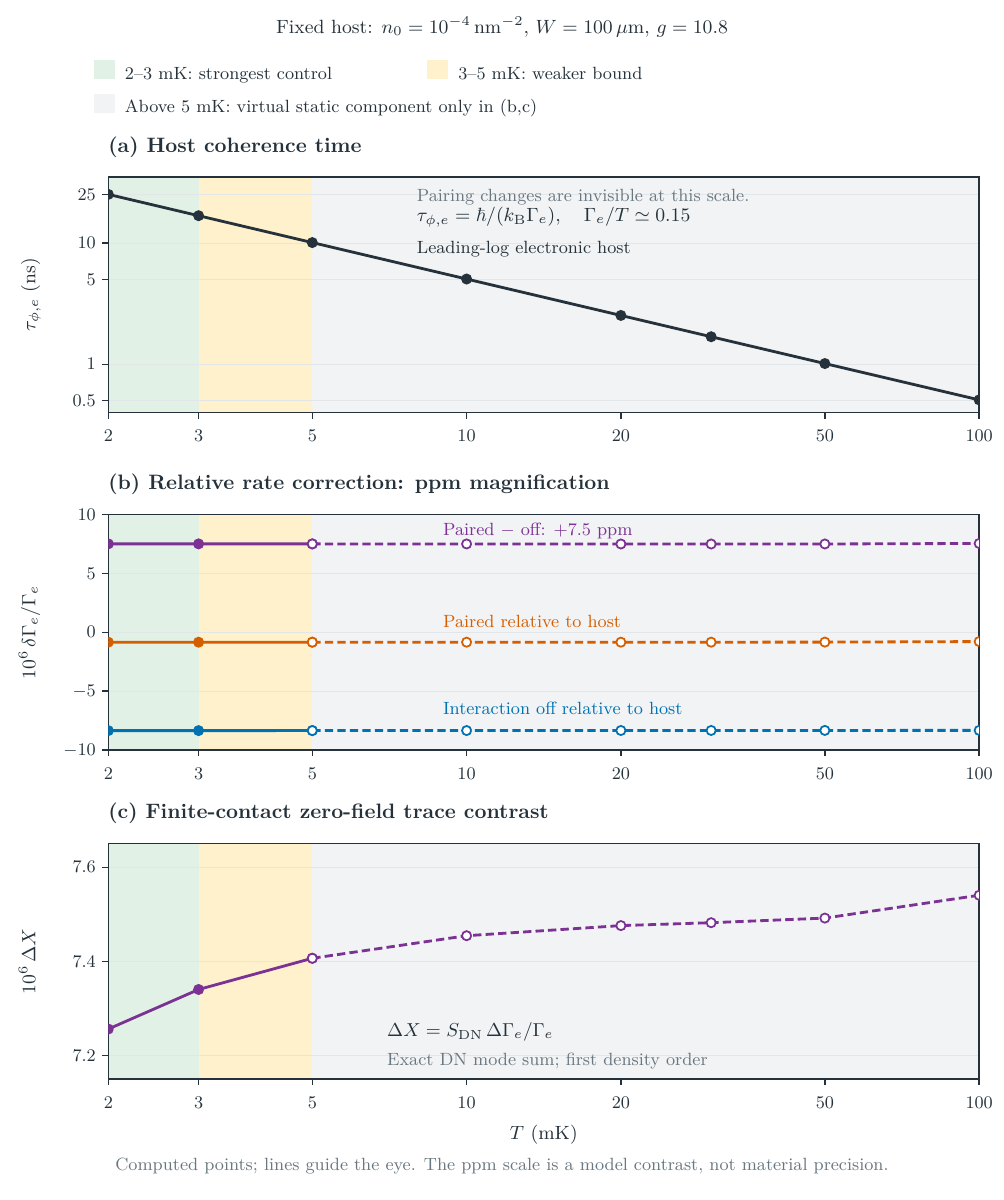}
\caption{Electronic background and its virtual-pairing correction in the
fixed leading-log model. The large lifetime scale and the small relative
contrast are displayed separately. In panels (b,c), values outside the
indicated low-temperature range show the static component only; they are not complete finite-temperature
predictions. The finite-device trace uses actual DN mode sums.}
\label{fig:virtual}
\end{figure}

Within this approximation, the full momentum integral gives
$\Delta\Gamma_e/\Gamma_e\simeq7.5\times10^{-6}$ at the illustrative density,
and $\Delta X\simeq(7.3$--$7.4)\times10^{-6}$ at $2$--$5$ mK.
The unpaired and paired virtual contributions to the rate at $5$ mK are
about $-8.35$ and $-0.84$ parts per million relative to the defect-free host.
The long-wavelength expression reproduces their difference within $0.2\%$.
The host coherence time is approximately $25$--$10$ ns over this interval;
the three lifetime curves would be visually coincident on ordinary axes.
Figure~\ref{fig:virtual} therefore also resolves the small signed contrast.

At a general paired-cell fraction, the same first-density result is
\begin{equation}
 \Gamma(f,T)=\Gamma_e(T)+n_0\big[(1-f)A_{\rm u}(T)+fA_{\rm p}(T)\big]
 +O(n_0^2),\qquad A_C=\left.\frac{\partial\Gamma_C}{\partial n_0}\right|_0.
 \label{eq:mixture}
\end{equation}
At low temperature the weighted contributions $(1-f)|A_{\rm u}|$ and
$f|A_{\rm p}|$ are equal when
$f\simeq0.91$ for this geometry. Below this fraction the unpaired-parent
screening correction is larger; above it the paired-cell correction is
larger. These are shares of a small negative screening correction, not two
independent positive dephasing rates. The ordinary electronic background
still dominates the total rate throughout the dilute example. Since both
coefficients are approximately proportional to $T$ here, this is primarily
a composition crossover, not a new temperature-driven regime.

\subsection{Scope and error controls}
For $0\le\omega<\Omega_\ast$, positivity of every residue in
Eq.~\eqref{eq:alpha} gives the matrix inequality
\begin{equation}
 0\preceq\boldsymbol\alpha_{\rm coh}(\omega)-\boldsymbol\alpha_0
 \preceq\frac{\omega^2}{\Omega_\ast^2-\omega^2}\boldsymbol\alpha_0.
 \label{eq:matrixbound}
\end{equation}
The two references are bounded separately before taking their signed
difference; relative errors cannot safely be assigned to a cancellation.
We propagate this bound through both inverse terms of
Eq.~\eqref{eq:frechet} over the classical Nyquist band $0<\omega<T$.
It does not bound frequencies outside that leading-log band.

For thermally active sources, an arbitrary closed electronic path obeys
\begin{equation}
 K_{\bm r}(\bm q,\omega,t)=2\left|\int_0^t\!\dd s\,
 e^{i\bm q\cdot\bm r(s)}\sin[\omega(s-t/2)]\right|^2
 \le2\left[\int_0^t\!\dd s\,|\sin[\omega(s-t/2)]|\right]^2.
 \label{eq:pathbound}
\end{equation}
The source calculation combines all coherent transitions and the full
population covariance of the same four-state generator. A screened-vertex
envelope bounds omitted population spectral mass rather than setting it to
zero. At $5$ mK the resolved source-only trace upper bound is about
$2\times10^{-17}$; assigning the entire diagonal population variance to an
arbitrary frequency distribution gives a much looser bound of order
$8\times10^{-12}$. At $10$ mK the latter rises to roughly $4\times10^{-3}$.
The wider temperature scan therefore cannot be presented as a uniformly
controlled static-response prediction. These are bounds on specified positive
source sectors; they do not by themselves bound signed total-field interference.

At the illustrative finite density, a further Cauchy--Schwarz envelope bounds
the possible cross term of each declared thermal source with the host field.
After time integration, the sum of the two-reference cross bounds is about
$1.2\times10^{-19}$, $4.8\times10^{-12}$ and $4.8\times10^{-6}$ at $2$, $3$
and $5$ mK, respectively. Thus $2$--$3$ mK provides strong separation from
these specified thermal remainders; the $5$ mK envelope already reaches
about $65\%$ of the virtual trace contrast and is only a weaker boundary
check. At $10$ mK this test ceases to constrain the contrast. The finite-density
Cauchy envelope is not a derivative bound as $n_0\to0$ and is not a proof of
all dispersive or electron-dressed quantum corrections. Section~5 of the Supplementary Material specifies the source sectors covered by this bound.

There is also an electronic-bath-induced quantum continuum beyond isolated
Lehmann lines and thermally activated population noise. It can persist in the
absorption spectrum at zero temperature \cite{Keil2001}. It is higher order in
local cluster--bath coupling and is not declared absent. A sampled local loss
parameter, $\|\alpha_0^{1/2}[\omega A(\omega)/2]\alpha_0^{1/2}\|$, is below
$3\times10^{-8}$ on the sampled $\Gamma_e\le\omega\le T$ grids at
$2$--$5$ mK. This
supports the leading weak-bath treatment but does not bound every real Lamb
shift or prove an all-orders observable error. The static parameters are
understood to include local renormalization.

At the baseline, the largest static matrix perturbation in the Nyquist band is about
$10^{-4}$. Solving the perturbed static RPA equation directly reproduces its
linear derivative to about $10^{-4}$ relative accuracy for the illustrated
small correction. This checks the algebraic screening expansion, not the
convergence of an interacting many-cell ensemble. Our primary result is the
first-density coefficient $\partial\Delta X/\partial n_0|_0$; the stated finite
$n_0$ multiplies that coefficient. The modest value of $g$, uncalculated
higher local bath orders and finite-device bath effects remain separate
physical uncertainties. Numerical convergence is not substituted for them.

\subsection{Response reversal within the same geometry}
\label{sec:map}
\begin{figure}[!tbp]
\centering\includegraphics[width=\linewidth]{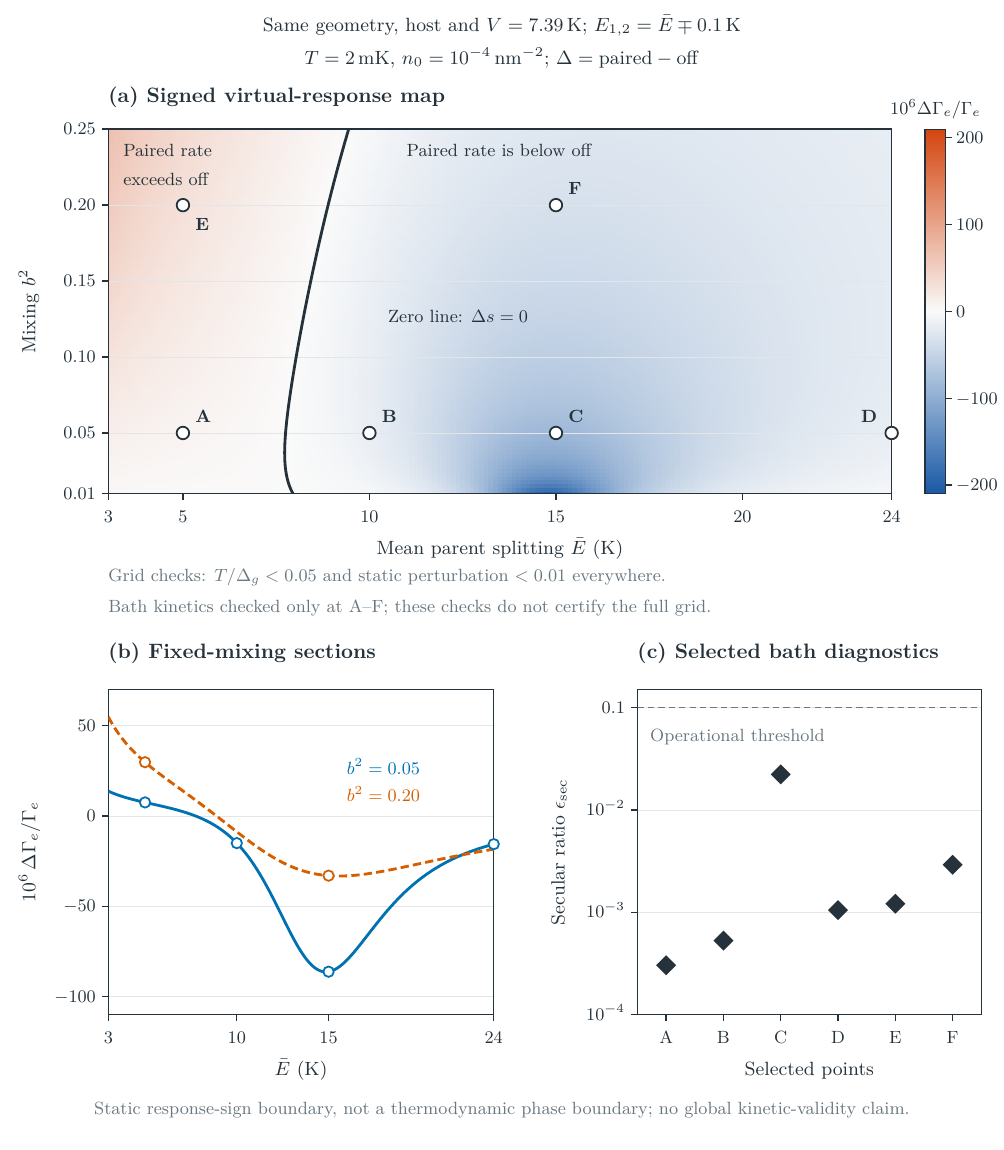}
\caption{Pairing response in one fixed electrostatic geometry at $2$ mK.
The parent energy and mixing are varied; all host and spatial parameters
remain fixed. The plotted quantity is the first-density virtual-screening
rate contrast, not an additional positive source rate. The charge-selection
zero line separates increases and decreases relative to the interaction-off
reference. Static/thermal checks apply to the sampled grid; common-bath
kinetics are checked only at the six labeled markers. The map does not
certify a full finite-temperature or material-level validity domain.}
\label{fig:map}
\end{figure}

The sign criterion is not restricted to the near-dark baseline. At
$T=2$ mK we retain its geometry, $V$, electron sheets, contacts, dipole length
and parent density, and vary only the internal parent parameters
$E_{1,2}=\bar E\mp0.1$ K and $b_1^2=b_2^2=b^2$.
Figure~\ref{fig:map} shows the full finite-$q$ matrix result for
$3\le\bar E\le24$ K and $0.01\le b^2\le0.25$.
The long-wavelength zero is $s_{\rm p}=s_{\rm u}$, with
$s_{\rm u}=2b^2\sum_i\tanh(E_i/2T)/E_i$; the finite-$q$ calculation has the
same sign at every sampled grid point. Both signs occupy extended regions.
The zero line ranges between approximately $7.7$ and $9.4$ K over
the scanned $b^2$ interval. It is a response crossover, not a thermodynamic
phase boundary.

For example, at $b^2=0.05$, raising $\bar E$ from $5$ to $10$ K changes
$\Delta\Gamma_e/\Gamma_e$ from $+7.5$ to $-15$ parts per million.
At $\bar E=15$ K it is about $-86$ parts per million: the paired common
susceptibility is now larger than that of the free parents and screening
lowers the electronic rate more strongly. The full scan spans roughly
$-200$ to $+69$ parts per million, still small corrections at the specified
density. A dimer does not have a fixed sign of coherence change even
within one electrostatic environment.

At every sampled point, $T/\Delta_g<0.05$ and the static perturbation
in the interaction metric is below $0.01$. Here $\Delta_g$ is the smaller
of the two ground-state excitation gaps. The minimum gap on the grid is
$0.197$ K and the maximum metric perturbation is about $0.00253$.
These are thermal and static screening checks, not a complete dynamical
validity mask. The common-bath kinetic checks are repeated only at the
six marked points; their largest linewidth-to-distinct-Bohr-separation
ratio is below $0.023$. The detailed $2$--$5$ mK source envelopes above
apply to the baseline, not automatically to the whole map. In particular,
a near-zero signed contrast cannot inherit a small relative remainder
from either reference. Section~7 of the Supplementary Material gives the grid definitions,
marker checks and independent static derivatives.

\section{A linked strain trajectory and its electronic background}
\label{sec:strain}
The two axes of the response map need not be independently tunable in a
device. We therefore consider uniaxial strain $u=\epsilon_{xx}$ measured in
the film, imposed by a mechanically driven support. Reversible strain
tuning of the Dirac spectrum has been demonstrated in flexible
Bi$_2$Se$_3$ films \cite{Floetotto2018}, and independent cryogenic strain
apparatus reaches amplitudes exceeding the $0.07\%$ sweep considered below
\cite{Hicks2014}. These are component demonstrations, not a realization of
our $80$ nm, bulk-insulating, normal-state device at $2$ mK. The original
Bi$_2$Se$_3$ experiment used much thinner, electron-doped, Nb-backed films
at $90$ K; its strain coefficients can only supply illustrative inputs here.

In the localized charge basis we prescribe
\begin{equation}
 H(u)=\sum_i\frac{\varepsilon_i(u)\tau_i^z+\Delta_i\tau_i^x}{2}
       +V(u)\tau_1^z\tau_2^z,\qquad
 \varepsilon_i(u)=\varepsilon_i(0)+\lambda_i u.
 \label{eq:strainH}
\end{equation}
Here $Q_i=\tau_i^z$, $\Delta_i$ is fixed, and $\lambda_i$ is the
\emph{full bias slope}; the strain term in $H$ is $\lambda_i u\tau_i^z/2$.
This model of strain tuning is supported by interacting-TLS spectroscopy
\cite{Lisenfeld2015}. We start from the same parents as before, so
$\varepsilon_i(0)=\sqrt{0.95}\,E_i(0)$ and
$\Delta_i=\sqrt{0.05}\,E_i(0)$. Consequently
\begin{equation}
 E_i(u)=\sqrt{\varepsilon_i(u)^2+\Delta_i^2},\qquad
 b_i(u)^2=\frac{\Delta_i^2}{E_i(u)^2}.
 \label{eq:linked}
\end{equation}
The parameters move along a continuous linked path, rather than along an
arbitrary horizontal line of Fig.~\ref{fig:map}. We choose
$\lambda_1=\lambda_2=1$ eV per unit strain. This value represents a strongly strain-coupled defect. A measurement on
the film would be needed to establish the magnitude and relative signs
of the two slopes.

The host changes along this path as well. We use the measured axial ratio
$\epsilon_{zz}/\epsilon_{xx}\simeq-0.43$ from
Ref.~\cite{Floetotto2018}, and explicitly assume transverse contraction
$\epsilon_{yy}=-0.3u$. Depths, film thickness and normal dipole lengths
follow the axial deformation; lateral pair separation follows $1+u$.
The number of original defects is conserved under the changing area.
The screened static Green function is reevaluated for $V(u)$ at each point.
Combining the reported Dirac binding-energy slope with the axial ratio gives
the conditional band input $\mu(u)=\mu(0)-(1.59\,\mathrm{eV})u$, where
$\mu(0)\simeq0.263$ eV is measured from the Dirac point. Its extrapolation
to this film and temperature is not a material calibration.

To retain uniaxial electronic anisotropy, define
$D_*=(D_xD_y)^{1/2}$ and $g_*=2\pi\nu D_*$. The transformation
\begin{equation}
 q_x=s\sqrt{D_*/D_x}\cos\theta,\qquad
 q_y=s\sqrt{D_*/D_y}\sin\theta
 \label{eq:anisotropicq}
\end{equation}
uses an area-preserving Cartesian rescaling, so
$\dd q_x\dd q_y=s\,\dd s\,\dd\theta$ and
$D_xq_x^2+D_yq_y^2=D_*s^2$.
We evaluate the Coulomb and defect vertices at the physical momentum
$\bm q$ and average the integrand over angle before integrating over $s$. The implicit infrared derivative is retained.
Contacts deform into a rectangle with eigenvalues
$\pi^2(D_xn^2/W_x^2+D_ym^2/W_y^2)$, $n\ge1,m\ge0$.
Section~8 of the Supplementary Material specifies the independently variable
transport-time and velocity-anisotropy inputs.

\begin{figure}[!tbp]
\centering\includegraphics[width=\linewidth]{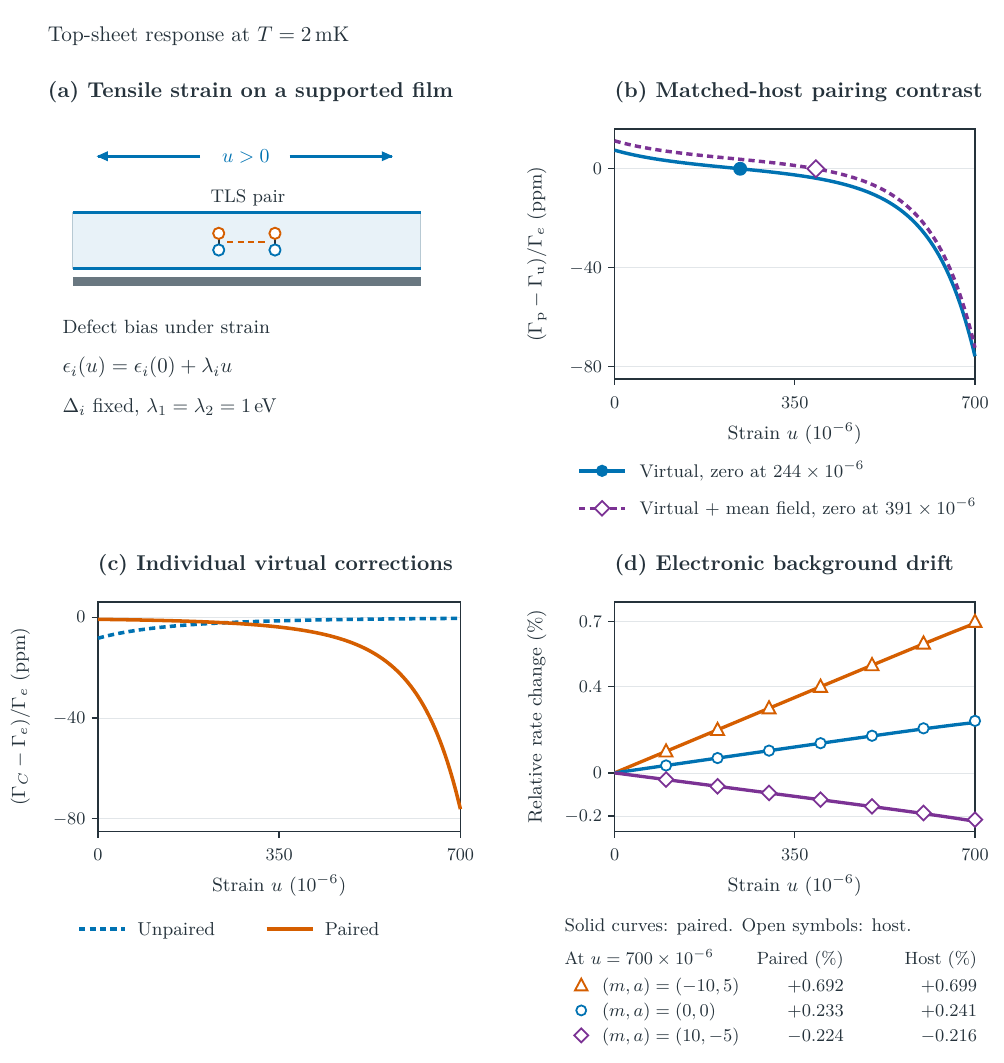}
\caption{Top-sheet rate response for linked strain tuning of a selected
dimer at $2$ mK.
(a) Proposed mechanical control; defect slopes are model inputs.
(b) The blue virtual contrast compares interaction-on and interaction-off
cells in the \emph{same instantaneous host}; the host itself changes with
strain. The dashed curve adds the specified fixed-chemical-potential
mean-field DOS channel. (c) The virtual corrections for unpaired parents
(blue dashed) and paired defects (orange solid) both remain negative.
(d) Solid curves give the total paired rates and open symbols give the
defect-free host rates with mean-density shifts compensated. Each series is
normalized to its own zero-strain rate. The table lists both endpoints at
$700$ microstrain.
The transport inputs $m=\dd\ln\tau_{\rm tr}/\dd u$ and
$a=\dd\ln v_x/\dd u=-\dd\ln v_y/\dd u$ are sensitivity tests, not measured
uncertainty bounds. The contrast zero is not a reversal of the total rate
or its strain derivative. The nominal band response and mean-charge
contribution are distinguished in the text.}
\label{fig:strain}
\end{figure}

For the nominal fixed-velocity, fixed-transport-time path at $2$ mK,
Fig.~\ref{fig:strain} gives a virtual-screening pairing contrast changing
from $+7.5$ to approximately $-76$ parts per million between $u=0$ and
$u=7\times10^{-4}$. Its zero lies near $u=2.44\times10^{-4}$
($0.024\%$). Freezing the host and geometry instead gives a zero within
$0.4$ microstrain of this value. Changing the bias-slope ratio to $0.8$ or
$1.2$ retains a crossing, whereas the opposite-slope control
$(\lambda_1,\lambda_2)=(1,-1)$ eV does not cross on the same interval.
Along the nominal equal-slope path, the ground gap stays above $0.21$ K
and the sampled static perturbation in the interaction metric stays
below $10^{-3}$. These checks support the selected path, not every possible
strain trajectory or a macroscopic distribution of defects.

At the end of the nominal sweep, about $92\%$ of the paired common-charge
polarizability comes from a bright transition at $2.41$~K. The lowest
transition, at $0.36$~K, supplies about $8\%$. A model retaining only
the lowest doublet would therefore miss most of the screening at this
endpoint.

The host rate rises by about $0.24\%$ over the nominal sweep,
whereas the virtual paired correction changes by only about $75$ parts per
million. Modest alternative transport slopes change even the sign of the
total strain response while preserving the pairing-contrast crossing.
Thus a raw transport curve cannot identify the charge-selection reversal
without independent host characterization.

Redistribution of the mean charge also changes the rate to first order
in defect density. For
fixed external chemical potential, the uniform screened potential is
\begin{equation}
 U_t=-U_b=\frac{n_0}{2}\frac{2\pi Cd}{1+\kappa L}
           \sum_i\langle Q_i\rangle,\qquad
 \frac{\delta\nu_t}{\nu}=-\frac{U_t}{\mu}
       =-\frac{\delta\nu_b}{\nu}.
 \label{eq:meanfield}
\end{equation}
Here $\kappa=2\pi C\nu$ and the DOS is locally linear in energy. At zero
strain, the paired-minus-unpaired top-surface shift is about $1.8$ $\mu$eV.
Differentiating the unequal-DOS Nyquist problem while holding velocities
and transport times fixed adds about $+3.8$ parts per million to the
pairing contrast. Including this static channel moves the crossing to
$u\simeq3.91\times10^{-4}$ for the top-sheet rate, with endpoint contrasts
about $+11$ and $-72$
parts per million. Sections~10 and~11 of the Supplementary Material derive and verify this
first-density correction. Changes of the cluster screening due to this
additional mean field enter its virtual contribution at higher density
order. Mean-induced elastic-disorder changes remain uncalculated.
For the initially symmetric sheets, the first-order Hartree rate changes
have opposite signs on the two surfaces. They cancel in an equally
weighted two-surface response. The value $3.91\times10^{-4}$ applies to the top-sheet rate.
For an unequally weighted film measurement the net mean-charge contribution
depends on the difference of the two surface weights, so its crossing
must be recalculated with those weights.

The two crossing locations correspond to different reference conditions:
compensated mean densities versus fixed external chemical potential with
the stated transport assumptions. Neither is a zero of the derivative of
the actual paired rate along the nominal strain sweep; that rate increases
monotonically on the sampled path, including the computed mean-field term.
The $V=0$ reference remains a theoretical counterfactual in both cases.

These predictions describe selected normal dipole pairs; multiplication by
$n_0/2$ illustrates an ensemble of equivalent cells. A broad distribution
of biases, orientations and signed strain couplings can smear or remove
the crossing. Establishing that distribution and the required bulk
insulation is a separate materials problem. The calculation supplies a
testable linked trajectory and an electronic-background budget, not a
guarantee of a measurable sign reversal in an uncharacterized film.

\section{Interpretation and experimental tests}
For a different geometry, the same matrix derivative weights the charge
combinations selected by its vertex $\boldsymbol h$. When several
sheet modes contribute, their weights and mixing must be retained. A small gap is useful only
when its transition carries the relevant spatial charge moment. Depending on
that projection, pairing can enhance or reduce the virtual-screening
correction. The common-mode darkening in this example is not a claim that
all dimers suppress screening.

A practical test starts with defect spectroscopy as a function of strain
and electric field, as demonstrated in other platforms
\cite{Lisenfeld2015,Bilmes2021}. Fitting the complete four-state spectrum
and transition strengths along the \emph{same} tuning path determines
$\varepsilon_i(u)$, $\Delta_i$, $V(u)$ and the electrically visible charge
projection. The prediction to test is the transfer of common-charge
oscillator strength and the crossing of $s_{\rm p}-s_{\rm u}$, with
$s_{\rm u}$ inferred from the fitted parents rather than from a physical
interaction-off switch. A susceptibility measurement must distinguish
coherent virtual response from population relaxation; the required
frequency window is above the relevant population rates and below the
bright excitation gaps. The fitted finite-temperature response can be
tested before attempting a $2$ mK transport experiment.

A subsequent transport experiment needs measured film strain, electron
temperature, surface densities and the conductivity tensor throughout the
sweep. Gate compensation is not independent of defect tuning: the gate
field also shifts $\varepsilon_i$, so the compensated path must be calibrated
again. Strain actuator heating, nonuniform transfer and static-disorder
changes require separate controls. Changing a gap alone is insufficient.
Section~11 of the Supplementary Material gives a background-subtraction error budget;
the precision it demands is a requirement, not demonstrated performance.

Local dielectric spectroscopy directly probes the redistribution of charge
response between bright and dark modes. A transport test would require
sensitivity to the predicted contrast, electron thermalization at millikelvin
temperatures and a finite-field analysis averaged over electron energies. Neither ideal bulk insulation at the
chosen $k_F$ nor the required defect population has been established in a
specific material. Higher-order transport effects in related films further
motivate comparing complete curves rather than fitted exponents
\cite{Shi2023,Hikami1980}.

The calculated rate remains approximately linear in temperature and does
not explain the sublinear dependence reported in the 2017 thin-film
experiment \cite{Liao2017}.
A conditional directed-dipole ensemble can generate a probe-weighted
$T\Omega^{-5/3}$ spectrum, but joint geometry, occupation and screening do
not generically preserve it; those separate reference calculations are
available in the computational archive on request. The low-temperature
sign criterion derived here is independent of that ensemble calculation.

\section{Conclusions}
A fixed-parent comparison of complete TLS cells distinguishes collective
softening from electrically visible polarization. Combining the cluster
susceptibility with the same electronic screened interaction includes the
induced/direct-field interference that a sum of independent positive noise
sources would miss. In the dilute, low-temperature virtual-transition limit,
a matrix derivative and the self-consistent infrared feedback determine the
signed change in the electronic Nyquist rate. Its long-wavelength sign is
set by the charge projection of the cluster susceptibility.

For the specified detuned dimer, the soft response is almost differential,
whereas the surface charge mode measures the common coordinate. Pairing
reduces the latter susceptibility by about $90\%$, weakens the defect-induced
screening and increases the electronic rate relative to the interaction-off
reference. The leading-log contrast is only about $7.5$ parts per million at
the illustrative parent density. Exact finite-device mode sums translate the
rate derivative into a return-trace derivative. Common-bath spectral and
population checks delimit the interpretation; they do not supply an
all-orders material prediction. The linked strain construction preserves a
contrast crossing while the geometry, screening and anisotropic host change.
The larger band drift and the separate mean-charge channel show why this
crossing need not appear as a reversal of the measured strain trace.
These results provide a charge-selection criterion, a response-sign map
and a conditional experimental test without identifying
a collective dephasing mechanism from a soft gap or fitted exponent alone.

\section*{Computational methods and reproducibility}
We diagonalized the four-state Hamiltonian and checked the equilibrium charge
response against finite differences of the Gibbs expectation values.
We tested the shared-bath kinetics using detailed balance and charge sum
rules. For the
electronic response, we compared the matrix derivative with finite
differences, evaluated its analytic long-wavelength limit and refined the
momentum quadrature. The Supplementary Material gives the numerical
discrepancies, the frequency ranges used in the bounds and the contact
boundary conditions.

\ack{The author formulated the research question, chose the matched comparison
and strain controls, directed the checks on the derivations and numerical
results, and interpreted their physical significance.
\par\smallskip\noindent\textit{AI disclosure.} OpenAI's Codex and
ChatGPT assisted with mathematical derivations, programming the
diagonalization, screening and plotting routines, literature searches,
figure preparation and drafting. The author takes responsibility for the analysis,
the interpretation and the final manuscript.}

\funding{The author acknowledges personal support through the International
Talents Introduction Project of the \emph{Sifang Talents} Gathering Plan of
Hainan Province, China.}
\section*{Competing interests}
The author declares no competing interests.
\roles{Z. Yue contributed conceptualization, methodology, investigation,
formal analysis, validation, and writing (review and editing).}
\section*{Data availability}
The numerical data, model inputs and Python scripts are available from
the corresponding author as a single archive upon reasonable request.
\section*{Supplementary Material}
The separate PDF under \emph{Ancillary files} on the arXiv abstract page
contains the derivations and numerical checks.

\begingroup\small\interlinepenalty=10000
\bibliographystyle{jpcm-numeric}
\bibliography{references}

\begin{thebibliography}{24}
\urlstyle{same}

\bibitem{Ahn2001}
Ahn K-H and Mohanty P 2001
Dephasing of electrons by two-level defects in quantum dots \emph{Phys. Rev. B}
  \textbf{63} 195301
  (\href{https://doi.org/10.1103/PhysRevB.63.195301}{doi:\,\nolinkurl{10.1103/PhysRevB.63.195301}})

\bibitem{Aleiner2001}
Aleiner I~L, Altshuler B~L and Galperin Y~M 2001
Experimental tests for the relevance of two-level systems for electron
  dephasing \emph{Phys. Rev. B} \textbf{63} 201401
  (\href{https://doi.org/10.1103/PhysRevB.63.201401}{doi:\,\nolinkurl{10.1103/PhysRevB.63.201401}})

\bibitem{BurinKagan1995}
Burin A~L and Kagan {\relax Yu} 1995
Low-energy collective excitations in glasses. New relaxation mechanism for
  ultralow temperatures \emph{J. Exp. Theor. Phys.} \textbf{80} 761--768
  (Corrected reprint of the 1994 article)
  \href{https://jetp.ras.ru/cgi-bin/dn/e_080_04_0761.pdf}{(publisher archive)}

\bibitem{Gutman2016}
Gutman D~B, Protopopov I~V, Burin A~L, Gornyi I~V, Santos R~A and Mirlin A~D
  2016
Energy transport in the {Anderson} insulator \emph{Phys. Rev. B} \textbf{93}
  245427
  (\href{https://doi.org/10.1103/PhysRevB.93.245427}{doi:\,\nolinkurl{10.1103/PhysRevB.93.245427}})

\bibitem{Faoro2015}
Faoro L and Ioffe L~B 2015
Interacting tunneling model for two-level systems in amorphous materials and
  its predictions for their dephasing and noise in superconducting
  microresonators \emph{Phys. Rev. B} \textbf{91} 014201
  (\href{https://doi.org/10.1103/PhysRevB.91.014201}{doi:\,\nolinkurl{10.1103/PhysRevB.91.014201}})

\bibitem{Mickelsen2023}
Mickelsen D~L, Carruzzo H~M and Yu C~C 2023
Interacting two-level systems as a source of {$1/f$} charge noise in quantum
  dot qubits \emph{Phys. Rev. B} \textbf{108} 195307
  (\href{https://doi.org/10.1103/PhysRevB.108.195307}{doi:\,\nolinkurl{10.1103/PhysRevB.108.195307}})

\bibitem{Liao2017}
Liao J, Ou Y, Liu H, He K, Ma X, Xue Q-K and Li Y 2017
Enhanced electron dephasing in three-dimensional topological insulators
  \emph{Nat. Commun.} \textbf{8} 16071
  (\href{https://doi.org/10.1038/ncomms16071}{doi:\,\nolinkurl{10.1038/ncomms16071}})

\bibitem{YuePreprint2026}
Yue Z 2026
Capacitance-controlled dielectric dephasing in topological-insulator films
  (\href{https://arxiv.org/abs/2612.08913}{arXiv:2612.08913})

\bibitem{Gornyi2004}
Gornyi I~V and Mirlin A~D 2004
Interaction-induced magnetoresistance in a two-dimensional electron gas
  \emph{Phys. Rev. B} \textbf{69} 045313
  (\href{https://doi.org/10.1103/PhysRevB.69.045313}{doi:\,\nolinkurl{10.1103/PhysRevB.69.045313}})

\bibitem{Wunsch2006}
Wunsch B, Stauber T, Sols F and Guinea F 2006
Dynamical polarization of graphene at finite doping \emph{New J. Phys.}
  \textbf{8} 318
  (\href{https://doi.org/10.1088/1367-2630/8/12/318}{doi:\,\nolinkurl{10.1088/1367-2630/8/12/318}})

\bibitem{You2021}
You X, Clerk A~A and Koch J 2021
Positive- and negative-frequency noise from an ensemble of two-level
  fluctuators \emph{Phys. Rev. Research} \textbf{3} 013045
  (\href{https://doi.org/10.1103/PhysRevResearch.3.013045}{doi:\,\nolinkurl{10.1103/PhysRevResearch.3.013045}})

\bibitem{Marquardt2007}
Marquardt F, von Delft J, Smith R~A and Ambegaokar V 2007
Decoherence in weak localization. {I}. {Pauli} principle in influence
  functional \emph{Phys. Rev. B} \textbf{76} 195331
  (\href{https://doi.org/10.1103/PhysRevB.76.195331}{doi:\,\nolinkurl{10.1103/PhysRevB.76.195331}})

\bibitem{vonDelft2007}
von Delft J, Marquardt F, Smith R~A and Ambegaokar V 2007
Decoherence in weak localization. {II}. {Bethe-Salpeter} calculation of the
  cooperon \emph{Phys. Rev. B} \textbf{76} 195332
  (\href{https://doi.org/10.1103/PhysRevB.76.195332}{doi:\,\nolinkurl{10.1103/PhysRevB.76.195332}})

\bibitem{Altshuler1982}
Altshuler B~L, Aronov A~G and Khmelnitsky D~E 1982
Effects of electron-electron collisions with small energy transfers on quantum
  localisation \emph{J. Phys. C: Solid State Phys.} \textbf{15} 7367--7386
  (\href{https://doi.org/10.1088/0022-3719/15/36/018}{doi:\,\nolinkurl{10.1088/0022-3719/15/36/018}})

\bibitem{Altshuler1998}
Altshuler B~L, Gershenson M~E and Aleiner I~L 1998
Phase relaxation of electrons in disordered conductors \emph{Physica E}
  \textbf{3} 58--68
  (\href{https://doi.org/10.1016/S1386-9477(98)00219-7}{doi:\,\nolinkurl{10.1016/S1386-9477(98)00219-7}})

\bibitem{LiaoTheory2017}
Liao Y, Levchenko A and Foster M~S 2017
Response theory of the ergodic many-body delocalized phase: {Keldysh
  Finkel'stein} sigma models and the 10-fold way \emph{Ann. Phys.} \textbf{386}
  97--157
  (\href{https://doi.org/10.1016/j.aop.2017.08.020}{doi:\,\nolinkurl{10.1016/j.aop.2017.08.020}})

\bibitem{Texier2004}
Texier C and Montambaux G 2004
Weak Localization in Multiterminal Networks of Diffusive Wires \emph{Phys. Rev.
  Lett.} \textbf{92} 186801
  (\href{https://doi.org/10.1103/PhysRevLett.92.186801}{doi:\,\nolinkurl{10.1103/PhysRevLett.92.186801}})

\bibitem{Keil2001}
Keil M and Schoeller H 2001
Real-time renormalization-group analysis of the dynamics of the spin-boson
  model \emph{Phys. Rev. B} \textbf{63} 180302
  (\href{https://doi.org/10.1103/PhysRevB.63.180302}{doi:\,\nolinkurl{10.1103/PhysRevB.63.180302}})

\bibitem{Floetotto2018}
Fl{\"o}totto D \emph{et al} 2018
In Situ Strain Tuning of the {Dirac} Surface States in {Bi$_2$Se$_3$} Films
  \emph{Nano Lett.} \textbf{18} 5628--5632
  (\href{https://doi.org/10.1021/acs.nanolett.8b02105}{doi:\,\nolinkurl{10.1021/acs.nanolett.8b02105}})

\bibitem{Hicks2014}
Hicks C~W, Barber M~E, Edkins S~D, Brodsky D~O and Mackenzie A~P 2014
Piezoelectric-based apparatus for strain tuning \emph{Rev. Sci. Instrum.}
  \textbf{85} 065003
  (\href{https://doi.org/10.1063/1.4881611}{doi:\,\nolinkurl{10.1063/1.4881611}})

\bibitem{Lisenfeld2015}
Lisenfeld J, Grabovskij G~J, M{\"u}ller C, Cole J~H, Weiss G and Ustinov A~V
  2015
Observation of directly interacting coherent two-level systems in an amorphous
  material \emph{Nat. Commun.} \textbf{6} 6182
  (\href{https://doi.org/10.1038/ncomms7182}{doi:\,\nolinkurl{10.1038/ncomms7182}})

\bibitem{Bilmes2021}
Bilmes A, Volosheniuk S, Brehm J~D, Ustinov A~V and Lisenfeld J 2021
Quantum sensors for microscopic tunneling systems \emph{npj Quantum Inf.}
  \textbf{7} 27
  (\href{https://doi.org/10.1038/s41534-020-00359-x}{doi:\,\nolinkurl{10.1038/s41534-020-00359-x}})

\bibitem{Shi2023}
Shi G, Gao F, Li Z, Zhang R, Gornyi I, Gutman D and Li Y 2023
Quantum corrections to the magnetoconductivity of surface states in
  three-dimensional topological insulators \emph{Nat. Commun.} \textbf{14} 2596
  (\href{https://doi.org/10.1038/s41467-023-38256-4}{doi:\,\nolinkurl{10.1038/s41467-023-38256-4}})

\bibitem{Hikami1980}
Hikami S, Larkin A~I and Nagaoka Y 1980
Spin-Orbit Interaction and Magnetoresistance in the Two Dimensional Random
  System \emph{Prog. Theor. Phys.} \textbf{63} 707--710
  (\href{https://doi.org/10.1143/PTP.63.707}{doi:\,\nolinkurl{10.1143/PTP.63.707}})
\end{thebibliography}
\endgroup
\end{document}